\documentclass[10pt,a4paper]{article}

\usepackage[utf8]{inputenc}
\usepackage[T1]{fontenc}      
\usepackage[english]{babel}

\usepackage{stix2} 

\usepackage[left=2.30cm, right=2.30cm, top=2.30cm, bottom=2.30cm]{geometry}
\usepackage{setspace}
\usepackage{indentfirst}
\usepackage[fleqn]{amsmath}
\usepackage{mathrsfs,amssymb}
\everymath{\displaystyle}

\usepackage{graphicx}
\usepackage{float}
\usepackage{booktabs}
\usepackage{multirow}
\usepackage{array}
\usepackage{longtable}
\usepackage[table]{xcolor}    
\usepackage{subfig}

\definecolor{blue}{rgb}{0.45, 0.66, 0.76}
\definecolor{bluecite}{rgb}{0.0, 0.0, 1.0}
\definecolor{pycrimson}{HTML}{DC143C}
\definecolor{pydarkorange}{HTML}{FF8C00}
\definecolor{pydarkblue}{HTML}{00008B}

\newcolumntype{?}[1]{!{\vrule width #1}}
\newcolumntype{M}[1]{>{\centering\arraybackslash}m{#1}}
\newcolumntype{R}[1]{>{\raggedright\arraybackslash}m{#1}}

\usepackage[toc,page]{appendix}
\usepackage[nottoc,numbib]{tocbibind}
\usepackage{url}
\usepackage{etoolbox}
\usepackage[colorlinks=true, linkcolor=bluecite, citecolor=bluecite, urlcolor=bluecite]{hyperref} 

\apptocmd{\normalsize}{%
	\setlength{\abovedisplayskip}{15pt plus 2pt minus 4pt}%
	\setlength{\belowdisplayskip}{15pt plus 2pt minus 4pt}%
	\setlength{\abovedisplayshortskip}{15pt plus 2pt minus 4pt}%
	\setlength{\belowdisplayshortskip}{15pt plus 2pt minus 4pt}%
}{}{}

\usepackage{titlesec}
\titleformat*{\section}{\normalsize\bfseries}        
\titleformat*{\subsection}{\normalsize\bfseries} 
\titleformat*{\subsubsection}{\normalsize\itshape} 

\addto\captionsenglish{%
	}

\usepackage[authoryear,round]{natbib}
\setcitestyle{authoryear,open={(},close={)},citesep={;},aysep={,},yysep={,}}

\begin{document}
\thispagestyle{empty}
\onehalfspacing


\begin{center}
\singlespacing
\LARGE
\hfill

\bf

INVESTIGATION OF NONLINEAR EDDY-VISCOSITY MODELS IN TRANSONIC AERODYNAMICS

\hfill
\end{center}


\onehalfspacing
\noindent \normalsize \textbf{Thamires das Chagas Silva}

\noindent  \small Instituto Tecnol\'{o}gico de Aeron\'{a}utica, 12228-900, S\~{a}o Jos\'{e} dos Campos, SP, Brazil

\noindent  th.daschagas@gmail.com \\

\noindent \normalsize \textbf{Murilo Luiz de Bitencourt}

\noindent  \small Universidade Federal de Santa Maria, 97105-900, Santa Maria, RS, Brazil

\noindent  murilobitenc@gmail.com \\

\noindent  \normalsize \textbf{João Luiz F.\ Azevedo}

\noindent  \small Instituto de Aeron\'{a}utica e Espa\c{c}o, 12228-904, S\~{a}o Jos\'{e} dos Campos, SP, Brazil

\noindent  joaoluiz.azevedo@gmail.com

\hfill

\hfill


\normalsize
\singlespacing
\noindent \it \textbf{Abstract:} This study is part of an ongoing validation process of nonlinear eddy-viscosity models in the simulation of aerodynamic flows relevant to the aeronautical industry.
The development of this research is driven by the need for a cost-effective approach to improving flow prediction accuracy for industrial aeronautical applications.
Despite the fact that the test cases here addressed are still fairly simple from a geometric perspective and are clearly verification/validation cases, they are quite representative of the flow phenomena of interest for the aeronautical industry.
The overall aim of this research is to investigate nonlinear eddy-viscosity models as a viable alternative for industrial applications.
Two explicit algebraic Reynolds stress models (EARSMs) are employed here, coupled with the 3-D Reynolds-averaged Navier-Stokes (RANS) equations.
Results of the transonic flow over the OAT15A airfoil shown that these models have the potential to enhance the accuracy of external aerodynamic flow simulations while keeping a computational cost comparable to those of linear eddy-viscosity turbulence models, which remain the industry standard up to this date.\\[-8pt]


\hfill

\hfill

\normalsize
\normalfont


\section{INTRODUCTION}
\label{sec:introduction}

In the routines of aeronautical engineering, different levels of mathematical formulations are used at various stages and for different interests in the development of an aircraft.
However, when the focus is on aerodynamic analysis and optimization, it is crucial to obtain more refined studies of the flow over these geometries.
Aeronautics flows are predominantly turbulent given the high Reynolds number characteristic of typical transonic flight conditions.
In these situations, accurate flow prediction relies on a good representation of turbulent effects.
Otherwise, complex phenomena such as boundary layer separation and shock-boundary layer interaction may not be predicted with sufficient accuracy, which is essential for applications as aerodynamic optimization, for example.

\citet{cfd2030vision} indicate that the Reynolds-averaged Navier-Stokes (RANS) equations should remain the best practical approach for realist problems in aeronautical engineering routines for many years due to the cost-effectiveness of the RANS approach.
The turbulence effects are included into the RANS equations by the Reynolds stress tensor modeling, $\tau _{ij} ^t$.
Linear eddy-viscosity models (LEVMs) adopt the Boussinesq hypothesis, which states a linear relationship between turbulence effects, represented by $\tau _{ij} ^t$, and the strain rate tensor of the mean velocity field.
Such an approach yields an isotropic behavior of the normal turbulent stresses.
The literature has shown that this approach may produce good results for complex geometries, as demonstrated in the work of \citet{biga2007}.
However, \citet{leschziner2000} observed that the linear relationship in these models limits their ability to accurately represent turbulence effects.
This limitation arises because the various types of strain produced by the interaction of turbulent fluctuations and the coupling of all the stress components depend on the anisotropy of the normal stresses in $\tau_{ij} ^t$.

Nonlinear eddy-viscosity models (NLEVMs) include nonlinear relationships between the Reynolds stress tensor and the strain rate tensor of the mean velocity field, allowing for the computation of anisotropic normal stresses.
This approach aims to capture more complex physical effects while keeping the structure of computational codes based on LEVMs.
Moreover, this approach also maintains the computational cost comparable to that of LEVMs.
Given this background, the motivation of this research is to investigate the capabilities of the NLEVMs as an alternative for the  aeronautical industry.
In particular, this study focus on explicit algebraic Reynolds stress models (EARSMs).
The methodology used in EARSMs is one of the ways to obtain a nonlinear eddy-viscosity model.
An EARSM is formed by a constitutive algebraic model to compute the anisotropy of the Reynolds stresses coupled with an eddy-viscosity model.
The constitutive model is derived from an algebraic expansion of the Reynolds stress tensor as a function of the strain rate tensor and the rotation rate tensor of the mean flow. 
This expansion explicitly relates the Reynolds stress tensor to the mean flow field through algebraic nonlinear terms, removing the isotropy assumption of the Boussinesq hypothesis.
This results in a nonlinear eddy-viscosity turbulence model with a computational cost similar to that of solving a two-equation linear eddy-viscosity turbulence model. 
This work addresses two EARSMs, labeled here as NLBSL, which was calibrated by \citet{hellsten}, and a modified version studied by Chagas Silva and Azevedo (2024a, 2024b), labeled as NLBSL-V2.
The results that will be discussed here focus exclusively on evaluating the capabilities of these models in transonic flows.
Investigations about other flight regimes relevant to aeronautical applications are ongoing but will not be addressed in this work.


\section{THEORETICAL FORMULATION}

\subsection{Reynolds-averaged Navier-Stokes equations}

The investigation conducted in this study focuses on transonic aerodynamic flows.
In the methodology used here, as described by Chagas Silva and Azevedo (2024a, 2024b), these flows are governed by the 3-D compressible RANS equations, coupled to an appropriate turbulence model.
The constitutive relations adopted in this methodology use the state equation assuming a thermally and calorically perfect gas, and define the viscous stress tensor for a Newtonian fluid.

In their conservative form, this system of equations can be expressed as
\begin{equation}\label{eq:ransConservativeForm}
\frac{\partial \mathbf{Q}}{\partial t} + \nabla \cdot \left(  \mathbf{F}_e - \mathbf{F}_v \right) = 0 \ ,
\end{equation}

\vspace{-30pt}

\begin{equation}\label{eq:Q}
\mathbf{Q} = \left[ \rho \hspace{0.2cm} \rho u \hspace{0.2cm} \rho v \hspace{0.2cm} \rho w \hspace{0.2cm} e \hspace{0.2cm} \rho \mathcal{T}_1 \hspace{0.2cm} \rho \mathcal{T}_2 \right] ^T \ , \vspace{0.2cm}
\end{equation}

\noindent where $\mathbf{Q}$ is the vector of conserved variables.
$\rho$ represents the density of the fluid, $u, v$ and $w$ are the components of the velocity vector in Cartesian coordinates, $\mathbf{v} = \{ u, v, w \}$, and $e$ is the total specific energy.
The variables $\mathcal{T}_1$ and $\mathcal{T}_2$ represent two turbulent properties, which are solved by a chosen turbulence model.
In this study, all turbulence models discussed are two-equation models, where properties solved by their transport equations are the mean turbulence kinetic energy, $k$, and the specific dissipation rate of turbulence, $\omega$.
Since the eddy-viscosity models investigated here are two-equation models, Eq.\ \eqref{eq:Q} was written for $\mathcal{T}_1$ and $\mathcal{T}_2$.
However, this approach can be extended to turbulence models with a different number of partial differential equations.

The vectors $\mathbf{F}_e$ and $\mathbf{F}_v$ represent the convective and viscous fluxes, respectively.
These vectors are expressed as
\begin{align}\label{eq:vector_inviscidFluxes}
\mathbf{F}_e = 
\begin{Bmatrix}
	\rho \mathbf{v} \\
	\rho u\mathbf{v} + p \hat{\iota}_x \\
	\rho v\mathbf{v} + p \hat{\iota}_y \\
	\rho w\mathbf{v} + p \hat{\iota}_z \\
	\big(e+p\big) \mathbf{v}           \\
	\rho \mathcal{T}_1 \mathbf{v} \\
	\rho \mathcal{T}_2 \mathbf{v} 
\end{Bmatrix} ,
\hspace{0.2cm}
\mathbf{F}_v = \frac{1}{Re} 
\begin{Bmatrix}
	0 \\
	\left( \tau _{xi} + \tau _{xi} ^t \right) \hat{\iota}_i \\
	\left( \tau _{yi} + \tau _{yi} ^t \right) \hat{\iota}_i \\
	\left( \tau _{zi} + \tau _{zi} ^t \right) \hat{\iota}_i \\
	\left( \beta_i + \beta_i ^t \right) \hat{\iota}_i \\
	\mu_{diff1} \mathcal{T}_1  \hspace{0.05cm} , _i \hspace{0.05cm} \hat{\iota}_i \\
	\mu_{diff2} \mathcal{T}_2  \hspace{0.05cm} , _i \hspace{0.05cm} \hat{\iota}_i \\
\end{Bmatrix} ,
\end{align}

\noindent with, $p$ denoting the static pressure, which is determined by the equation of state.
The viscous stress tensor is defined for a Newtonian fluid and $\beta_i = \tau_{ij} u_j - q _{Hi} $, where $q _{Hi}$ is the heat flux vector.
The properties $\tau _{ij} ^t$ and $\beta_i ^t$ include terms that arise from the time-averaging process applied to the original Navier-Stokes equations in order to obtain the RANS equations and are now responsible for representing turbulence effects in the flow.
The modeling of these terms in this work is discussed below, together with the modeling of $\mu_{diff1}$ and $\mu_{diff2}$.


\subsection{Nonlinear eddy-viscosity model formulations}

The nonlinear models studied here are explicit algebraic Reynolds stress models (EARSMs).
The primary closure consists of an eddy-viscosity model, calibrated by Hellsten (2005) using the constitutive algebraic model derived by Wallin and Johansson (2000).
This approach divided the Reynolds stress tensor into an isotropic part and an anisotropic part, which is written as
\begin{equation}\label{eq:tau_Boussinesq}
\tau_{ij} ^t = \mu_t \left( \frac{\partial u_i}{\partial x_j} + \frac{\partial u_j}{\partial x_i} \right) - \frac{2}{3} \rho k \delta_{ij} - a_{ij} ^{(ex)} \rho k \ .
\end{equation}

\noindent The extra anisotropic tensor, $a_{ij}^{(ex)}$, is fully determined by the constitutive model as a function of the strain rate tensor and of the rotation rate tensor, $\mathbf{S}$ and $\mathbf{\Omega}$, respectively.
For the 3-D case, the final form obtained by \citet{wallinjohansson2000} for the $a_{ij}^{(ex)}$ tensor is
\begin{align}\label{eq:aij_ex}
\textbf{a}^{(ex)} & = \beta_3 \bigg( \tilde{\pmb{\Omega}}^2 - \frac{1}{3} 
II_{\Omega} \textbf{I}\bigg) + \beta_4 \bigg( \tilde{\textbf{S}} 
\tilde{\pmb{\Omega}} - \tilde{\pmb{\Omega}} \tilde{\textbf{S}} \bigg) 
\nonumber \\
& + \beta_6 \bigg( \tilde{\textbf{S}} \tilde{\pmb{\Omega}}^2 + 
\tilde{\pmb{\Omega}}^2 \tilde{\textbf{S}} - II_{\Omega} \tilde{\textbf{S}} - \frac{2}{3} IV \textbf{I} \bigg) + \beta_9 \bigg( \tilde{\pmb{\Omega}} 
\tilde{\textbf{S}} \tilde{\pmb{\Omega}}^2 - \tilde{\pmb{\Omega}}^2 
\tilde{\textbf{S}} \tilde{\pmb{\Omega}} \bigg) \ .
\end{align}

\noindent Tensorial notation is used here and $\mathbf{I}$ is the identity tensor.
$\tilde{\textbf{S}}=\tau \mathbf{S}$ and $\tilde{\pmb{\Omega}}=\tau \mathbf{\Omega}$ are normalized tensors and $\tau$ is a characteristic time of the turbulence, defined by the constitutive model.
The $\beta$ coefficients are obtained as functions of the invariants of the $\mathbf{S}$ and $\mathbf{\Omega}$ tensors. For both nonlinear turbulence models, the eddy-viscosity coefficient, $\mu_t$, is defined by the constitutive model as
\begin{equation}\label{eq:mu_t}
\mu_t = C_{\mu} ^{eff} \rho k \tau \ ,
\end{equation}

\noindent where the $C_{\mu}^{eff}$ coefficient is defined as
\begin{equation}\label{eq:c_mu}
C_{\mu} ^{eff} = - \frac{1}{2} \left( \beta_1 + II_{\Omega} \beta_6 \right) \ .
\end{equation}

The constitutive model is, then, coupled with the eddy-viscosity model.
\citet{hellsten} used an eddy-viscosity model obtained from the $k$-$\omega$ model known as the BSL model, derived by \citet{menter1993}. It is worth noting that the BSL model is essentially identical to the SST model \citep{menter1993}, except for the definition of the eddy-viscosity coefficient.
The nonlinear model resulting from the original calibration made by \citet{hellsten} is referred to as NLBSL model in this work. 
Originally, this model was calibrated for high-lift flows.
However, shock waves are fairly common in aeronautical applications and are an important focus of this ongoing study, since these flows involve strong compressibility effects.
Based on previous results obtained by \citet{biga2007}, the original NLBSL model was modified by the present authors.

In the NLBSL model, the production term of the $\omega$-equation is divided by $k/\omega$.
Since the BSL model defines the eddy-viscosity coefficient as $\mu_t = \rho k / \omega$, this is essentially equivalent to dividing the production term by $\mu_t$.
The modification in the NLBSL model directly applies $\mu_t$ in the denominator of the production term instead of $k/\omega$, since $\mu_t$, now, has a new definition.
The modified model is referred to here as NLBSL-V2, and its $\omega$-equation is written as
\begin{equation} \label{eq:eq_omega_nlbsl2}
\frac{\partial (\rho \omega)}{\partial t} +
\frac{\partial (\rho u_j \omega)} 
{\partial x_j} = \gamma \frac{P_k}{\nu_t} - \beta \rho \omega^2
+ \frac {\partial}{\partial x_j} \bigg[ (\mu + \sigma_{\omega}\mu_t) \frac{\partial 
\omega}{\partial x_j} \bigg] + \sigma_d \frac{1}{\omega} \text{max} \bigg(\frac 
{\partial k}{\partial x_j} \frac{\partial \omega}{\partial x_j}; 0 \bigg) \ .
\end{equation}

\noindent This is the unique difference between the NLBSL-V2 and the original NLBSL.
The complete mathematical expressions for NLBSL model can be seen in \citet{hellsten}, while \citet{wallinjohansson2000} detail the constitutive model.
Further details on NLBSL-V2 can be found in \citet{thamires2021}, and Chagas Silva and Azevedo (2024a, 2024b).

Concerning the remaining terms in the RANS equations that need to be modeled, the NLBSL and NLBSL-V2 models follow the recommendations of \citet{tmrsite} and \citet{wilcoxCFD}.
In Eq.\ \eqref{eq:vector_inviscidFluxes}, $\beta_i ^ t$ denotes the terms related to turbulent contribution presents in the energy equation, where
\begin{equation}\label{eq:beta_t}
\beta_i ^t = \tau_{ij} ^t u_j - q_{H_i} ^t + d_i ^t \ .
\end{equation}

\noindent In Eq.\ \eqref{eq:beta_t}, the turbulent heat-flux vector, $q_H ^t$, is modeled similar to the heat flux vector,
\begin{equation}
q_{H_i} ^t = - \frac{\gamma \mu_t}{Pr_t} \frac{\partial (e_i)}{\partial x_i	} \ ,
\end{equation}

\noindent where $\gamma$ is the ratio of specific heats of the fluid, $\mu_t$ is the eddy-viscosity coefficient defined by the turbulence model, and $Pr _t$ is the turbulent Prandtl number, typically assumed as $Pr_t = 0.9$ for compressible flows.
The turbulent diffusion term, $d_i ^t$, can be modeled following the expression
\begin{equation}
d_i ^t = \left( \mu + \frac{\mu_t}{\sigma _k} \right) \frac{\partial k}{\partial x_i} \ ,
\end{equation}

\noindent where $\sigma_k$ is a constant associated to the modeling equation for the mean specific turbulent kinetic energy, $k$, equation.
The modeling of $\mu_{diff1}$ and $\mu_{diff2}$ also depends on the turbulence model used.
For the three closures adopted here, these coefficients are given, respectively, as
\begin{equation}
\mu_{diff1} = \left( \mu + \sigma_k \mu_t \right) \ , \hspace{1cm}
\mu_{diff2} = \left( \mu + \sigma_{\omega} \mu_t \right) \ ,
\end{equation}

\noindent and $\sigma_{\omega}$ is a constant associated to the modeling equation for the turbulence dissipation, {\em i.e.}, the $\omega$ equation.


\section{RESULTS}

The study case of the transonic flow over the OAT15A airfoil is considered here.
The flow conditions are Mach number $0.724$, $Re$\hspace{0.1cm}$=$\hspace{0.1cm}$3$$\times$$10^6$ based on the airfoil chord of 1 meter, air temperature of $246.66$ K, and the airfoil angle of attack is $1.15$ deg.
The results for this study case are compared with the experimental data described by \citet{oat15a}, labeled in the reference as case A-11, and with results from the version of SST turbulence model calibrated by \citet{menterKuntzLangtry2003}.

\begin{figure}[b!]
\centering
\subfloat[Coarse mesh.]{\includegraphics[trim={0.3cm 0.1cm 0.6cm 0.1cm},clip,width=.3\textwidth]{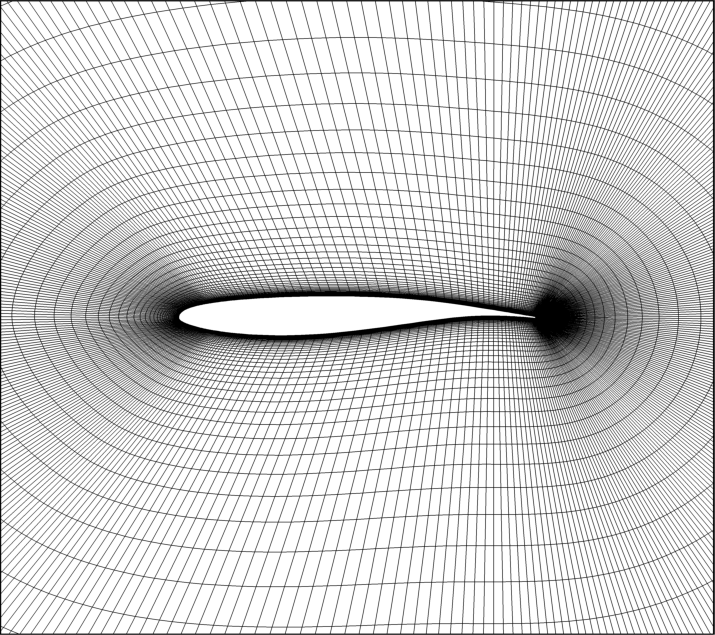}} \hspace{0.1cm}
\subfloat[Medium mesh.]{\includegraphics[trim={0.3cm 0.1cm 0.6cm 0.1cm},clip,width=.3\textwidth]{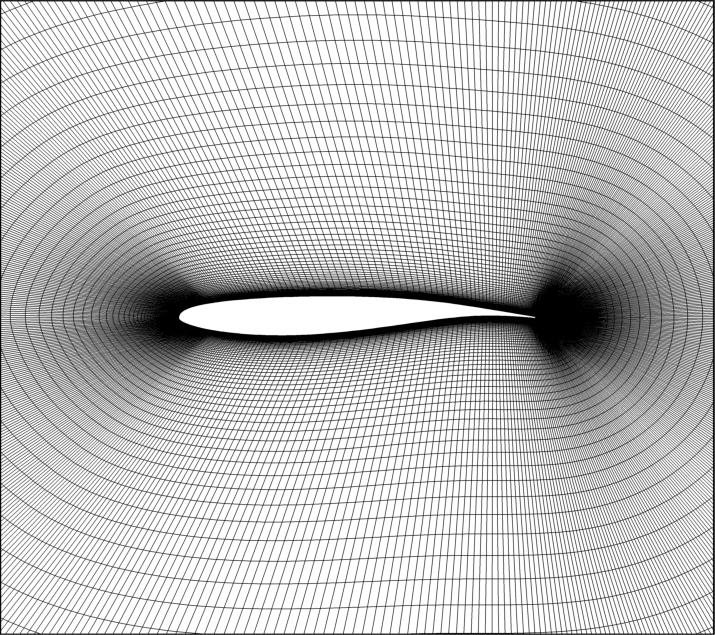}} \hspace{0.1cm}
\subfloat[Fine mesh.]{\includegraphics[trim={0.3cm 0.1cm 0.6cm 0.1cm},clip,width=.3\textwidth]{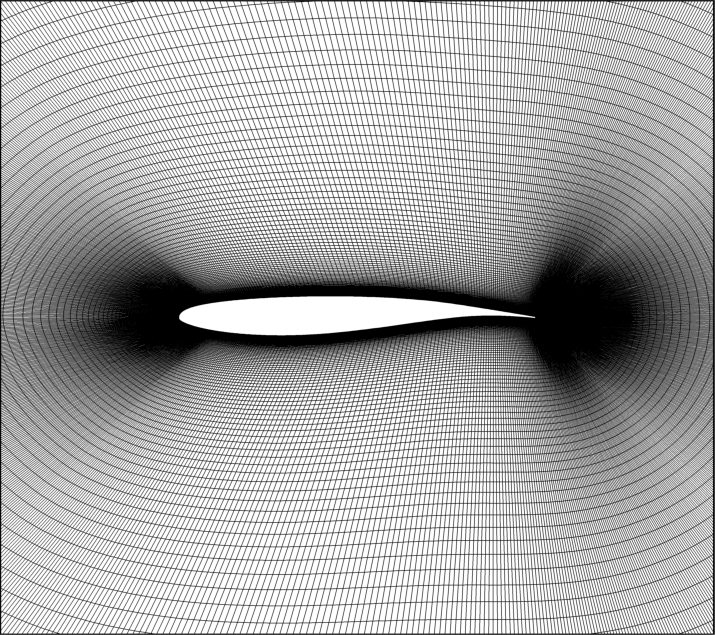}}
\vspace{-5pt}
\caption{View of the three meshes used in the OAT15A test case.}
\label{fig:oat15a_meshes}
\end{figure}

\begin{figure}[hbt!]
\centering
\includegraphics[trim={0.3cm 0.cm 0.6cm 0.0cm},clip,width=.355\textwidth]{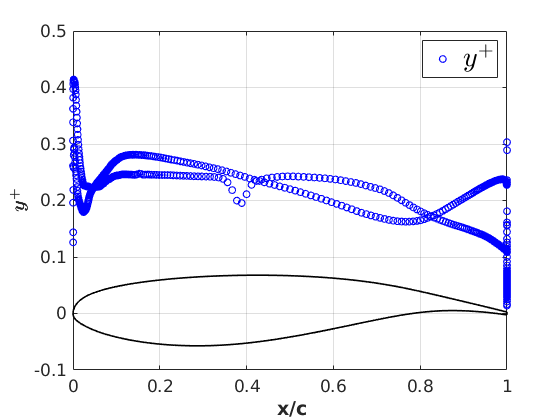}
\vspace{-5pt}
\caption{Values of $y^+$ over the OAT15A airfoil for the fine mesh employed here.}
\label{fig:oat15a_meshes_yplus}
\end{figure}

Three hexahedral mesh levels are used in this study, and they are shown in Fig.\ \ref{fig:oat15a_meshes}.
The coarse mesh consists of 100 volumes along both the airfoil and the normal direction.
A global refinement factor of 1.5 is applied between each mesh level and a 1.1 growth factor in the wall normal direction is used.
All meshes follow the recommended $y^+$ spacing of $y^+<1$ for the first cell center from the wall over the entire airfoil.
This parameter helps to ensure a good resolution of the wall effects in the simulations.
Figure \ref{fig:oat15a_meshes_yplus} shows the $y^+$ values over the airfoil for the fine mesh employed in this test case.

Tables \ref{tab:oat15a_cl} and \ref{tab:oat15a_cd} show the aerodynamic coefficient values obtained with the two nonlinear turbulence models and the SST turbulence model. The percentages reported in Tables 1 and 2 represent the relative error with respect to the experimental data, calculated as the absolute difference between the numerical and experimental values, normalized by the experimental value and expressed as a percentage. Experimental values were extracted by interpolation from plots available by \citet{oat15a}.
For this flow condition, the reference data are $C_L = 0.5949$ and $C_D=0.0106$.
Looking at the $C_L$ results in Tab.\ \ref{tab:oat15a_cl}, one can observe that the percentage error variation with the mesh refinement is small when using the same turbulence model.
However, the NLBSL-V2 results exhibit a lower percentage error compared to the other models.
In general, there is a noticeable gap between the computed coefficients and the experimental values.
For the $C_D$ coefficients, Tab.\ \ref{tab:oat15a_cd}, the error percentage is larger for the three turbulence models compared to the error percentage of the $C_L$ coefficients.
Furthermore, the $C_D$ coefficients are affected more significantly by changes in mesh refinement.
However, despite this sensitivity, the variations between consecutive mesh levels for the same turbulence model are lower than $2\%$.
This is valid for the three turbulence closures used.

\begin{table}[hbt!]
\captionsetup{justification = centering}
\caption{Lift coefficients ($C_L$) from OAT15A airfoil case and the percentage of the error for each simulation.}
\label{tab:oat15a_cl}
\vspace{-5pt}
\centering
\begin{tabular}{l|cc|cc|cc}
	\toprule
	Mesh Level & SST & $\%$\textsubscript{SST} & NLBSL & $\%$\textsubscript{NLBSL} & NLBSL-V2 & $\%$\textsubscript{NLBSL-V2} \\ \midrule
	Coarse  & 0.68081 & 14.4 & 0.68221 & 14.7 & 0.66006 & 11.0 \\
	Medium & 0.68216 & 14.7 & 0.68257 & 14.7 & 0.66033 & 11.0 \\
	Fine   & 0.68329 & 14.9 & 0.68368 & 14.9 & 0.66122 & 11.1 \\
	\bottomrule
\end{tabular}
\end{table}

\vspace{-20pt}

\begin{table}[hbt!]
\captionsetup{justification = centering}
\caption{Drag coefficients ($C_D$) from OAT15A airfoil case and the percentage of the error for each simulation. Values of drag in drag counts.}
\label{tab:oat15a_cd} 
\vspace{-5pt}
\centering
\begin{tabular}{l|cc|cc|cc}
	\toprule
	Mesh Level & SST & $\%$\textsubscript{SST} & NLBSL & $\%$\textsubscript{NLBSL} & NLBSL-V2 & $\%$\textsubscript{NLBSL-V2} \\ \midrule
	Coarse  & 126.51 & 19.3 & 129.76 & 22.4 & 121.11 & 14.3 \\
	Medium & 124.00 & 17.0 & 127.79 & 20.6 & 118.91 & 12.2 \\
	Fine   & 122.10 & 15.2 & 126.86 & 19.7 & 117.87 & 11.2 \\
	\bottomrule
\end{tabular}
\vspace{0.1cm}
\end{table}

Such results show that mesh independence has not yet been achieved.
Given the purpose of this work, such changes in aerodynamic coefficients are considered very small and, hence, the fine mesh is considered sufficiently refined to continue the investigations of this study case. The disparity between the numerical and experimental values can also be attributed to the fact that no model can be able to capture the transition near the leading edge, at $x/c=0.13$, approximately, since the simulations are run under the assumption of fully turbulent flow.

It is important to observe from results presented in Tabs.\ \ref{tab:oat15a_cl} and \ref{tab:oat15a_cd} that each turbulence model seems to converge to different values of the aerodynamic coefficients.
This is expected, because, as discussed in Sect.\ 2, the turbulence model is part of the physical formulation.
Therefore, for simulations using different turbulence models, the solutions should be also different from each other.

\begin{figure}[htb!]
\centering
\vspace{-10pt}
\subfloat[View of the entire airfoil.]{\includegraphics[trim={2.1cm 7cm 3.1cm 7.5cm},clip, width=0.43\linewidth]{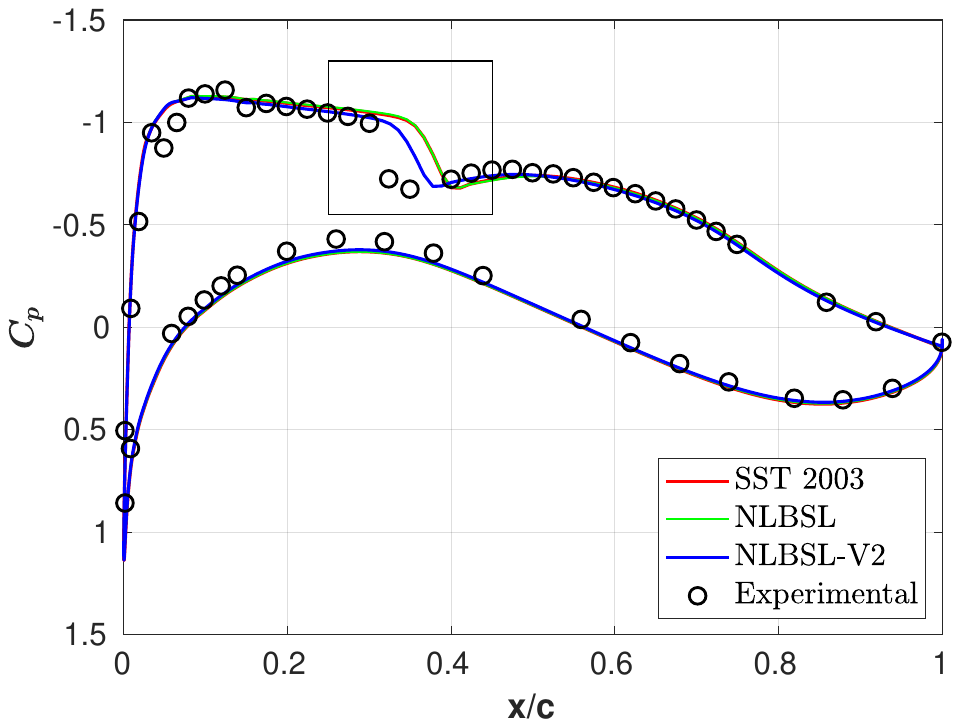}}
\hspace{0.5cm}
\subfloat[Zoomed-in view of the shock region.]{\includegraphics[trim={2.1cm 7cm 3.1cm 7.5cm},clip, width=0.43\linewidth]{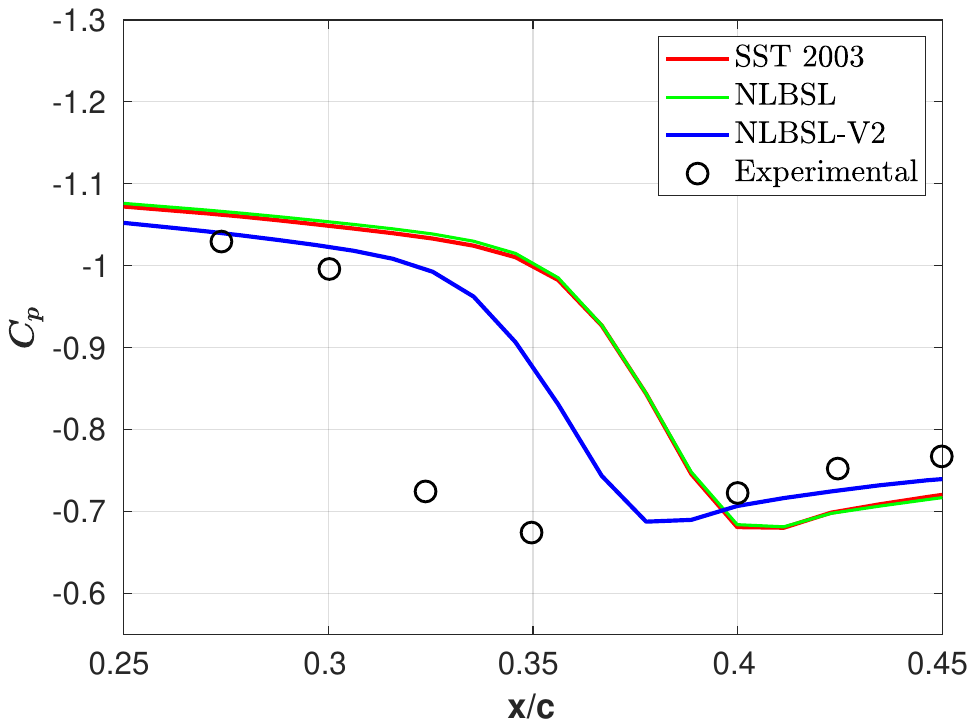}}
\vspace{-5pt}
\caption{\label{fig:oat15a_cp} Pressure coefficient distributions over the OAT15A airfoil using the fine mesh.}
\end{figure}

Figure \ref{fig:oat15a_cp} shows the results of the pressure coefficient distributions over the OAT15A airfoil obtained with the fine mesh.
The square drawn in Fig.\ \ref{fig:oat15a_cp}a highlights the shock wave region, which is displayed in an enlarged view in Fig.\ \ref{fig:oat15a_cp}b. 
The three turbulence models have the same representation of the pressure coefficients on the lower surface of the airfoil, although there are small differences from the experimental data.
On the upper surface, the results among the different turbulence models are very close, except for the shock wave region.
As one should expect, none of the turbulence models is able to capture the laminar-turbulent transition that can be observed in the experimental data close to the leading edge, at $x/c$ approximately $0.13$, since the simulations are performed considering fully turbulent flow.

The solutions of the SST and NLBSL models, red and green curves, respectively, are very close to each other over all regions of the airfoil.
The NLBSL closure, originally developed for high-lift flows, was derived from the BSL model, an earlier version of the SST model.
Since high-lift conditions have relatively low speeds, compressibility effects are less significant than in a transonic flow. 
This is an indication of why the NLBSL model, even being a more advanced turbulence model, has a behavior similar to the SST model in this case. While no turbulence model accurately captures the shock wave location, the solution obtained by the NLBSL-V2 model, the blue curve, shows better agreement with experimental data.
This suggests that the modification made in the production term of $\omega$ in the original NLBSL model significantly improved the sensitivity of the model to compressibility effects, enhancing its performance in transonic flows.


\section{CONCLUSIONS AND FUTURE RESEARCH}

The behavior of the NLBSL-V2 model is the result of a more advanced turbulence model, considering an anisotropic formulation together with compressibility effects.
However, in this case, the compressibility effects are predominant over the anisotropy effects. 
This can be stated because the NLBSL turbulence model, which also has an anisotropic formulation, was not able to capture the shock wave location with more accuracy than the SST model solution. 
The difference between blue and green curves is only due to compressibility effects.

Given these results, which are very encouraging, we will continue to explore these nonlinear turbulence models.
Despite the fact that the test cases here addressed are still fairly simple from a geometric perspective and are clearly verification/validation cases, they are quite representative of the flow phenomena of interest for the aeronautical industry.
More test cases are in progress to complete the verification/validation of these models for transonic flows.
These cases include simulations of the RAE 2822 and NACA 0012 airfoils.


\section{ACKNOWLEDGEMENTS}

The authors acknowledge the financial support provided by Fundação de Amparo à Pesquisa do Estado de São Paulo, FAPESP, under the Research Grants No.~2013/07375-0, 2021/11258-5, and 2023/09177-2\@. The availability of the computational resources from the Center for Mathematical Sciences Applied to Industry, CeMEAI, also funded by FAPESP, was essential for the present research. The authors are also grateful for the support provided by Coordenação de Aperfeiçoamento do Pessoal de Nível Superior, CAPES, under the Grant No.~88887.799421/2022-00, and for the scientific initiation scholarship under Fundação Casimiro Montenegro Filho, FCMF, Grant No.~2025/253, associated to the Engineering Research Center for the Aerial Mobility of the Future, FLYMOV. The authors further acknowledge the support provided by Conselho Nacional de Desenvolvimento Científico e Tecnológico, CNPq, under the Research Grant No.~315411/2023-6\@.


\bibliography{bibfile}
\bibliographystyle{myapalike} 


\section{RESPONSIBILITY NOTICE}

The authors are solely responsible for the printed material included in this paper.

\end{document}